\pdfoutput=1
\documentclass[journal]{IEEEtran}

\usepackage{iftex}
\ifXeTeX
  \usepackage{fontspec}
\fi
\usepackage[nocompress]{cite}
\usepackage{amsmath,amssymb,amsfonts}
\usepackage{bm}
\usepackage{graphicx}
\usepackage{booktabs}
\usepackage{multirow}
\usepackage{array}
\usepackage{xcolor}
\usepackage{algorithm}
\usepackage{algpseudocode}
\usepackage{tikz}
\usetikzlibrary{positioning,arrows.meta,fit,calc,shapes.geometric,backgrounds,decorations.pathreplacing}
\usepackage[hidelinks]{hyperref}

\newcommand{\sysname}{Cockatiel Singer}
\newcommand{\method}{AAPO}
\newcommand{\methodlong}{Attention-Anchored Policy Optimization}

\newcommand{\E}{\mathbb{E}}
\newcommand{\JSD}{\mathrm{JSD}}
\newcommand{\KL}{\mathrm{KL}}
\newcommand{\eos}{\langle\mathrm{eos}\rangle}
\newcommand{\bos}{\langle\mathrm{bos}\rangle}
\newcommand{\Vm}{\mathcal{V}_{\mathrm{m}}}
\newcommand{\Dec}{\mathcal{D}}

\newtheorem{proposition}{Proposition}
\begin{document}
\bstctlcite{IEEEexample:BSTcontrol}

\title{\sysname{}: A Unified Song Foundation Model with Attention-Anchored Post-Training}

\author{Xiangyu~Zhang, Xiaohuai~Le, Lishi~Zuo, Xiong~Cai, Xinlei~Niu, Daijiao~Liu, Xianjun~Xia, Chuanzeng~Huang, and~Lina~Yao%
\thanks{Xiangyu Zhang is with the University of New South Wales, Sydney, NSW 2052, Australia, and also with ByteDance.}%
\thanks{Xiaohuai Le, Lishi Zuo, Xiong Cai, Xinlei Niu, Xianjun Xia and Chuanzeng Huang are with ByteDance.}%
\thanks{Daijiao Liu and Lina Yao are with the University of New South Wales, Sydney, NSW 2052, Australia.}%
\thanks{Corresponding author: Xiangyu Zhang.}%
\thanks{Audio demos are available at \url{https://tonyyouyou.github.io/cockatiel-singer-demo/}.}%
}

\markboth{Preprint}%
{Zhang \MakeLowercase{\textit{et al.}}: \sysname{}}

\maketitle

\begin{abstract}
Song generation confronts a gap between representational fidelity and autoregressive reliability. At comparable per-token capacity, higher frame rates can preserve more temporal and acoustic detail, but lengthen the prediction chain over which errors accumulate; lower rates ease modeling but can limit fidelity. This tension is acute for music, where vocals and accompaniment evolve together over minutes. Specialized predictors distribute the modeling burden, but can complicate direct transfer of a text language model's instruction-following behavior. We present \sysname{}, which retains a 25-Hz mixed-music representation and one pretrained instruct backbone, addressing long-horizon generation through post-training. On-policy self-distillation offers dense token-level feedback, yet disrupts normal continuation in our music experiment. We hypothesize that its transfer to music is limited partly by representational ambiguity: similar musical content can correspond to substantially different token sequences. Perturbation probes reveal low code agreement despite high audio-embedding similarity. This motivates \methodlong{} (\method{}), which combines rewards on decoded songs with an attention anchor on context usage. The anchor allows code predictions to change while regulating how the model draws on lyrics, directions and musical history. SongEval, SongBench and Audiobox evaluations show improved generation over supervised training; under the same reward, the anchor further raises all three scores and retains more text alignment and measured model behavior than unanchored optimization.
\end{abstract}


\section{Introduction}
\label{sec:intro}

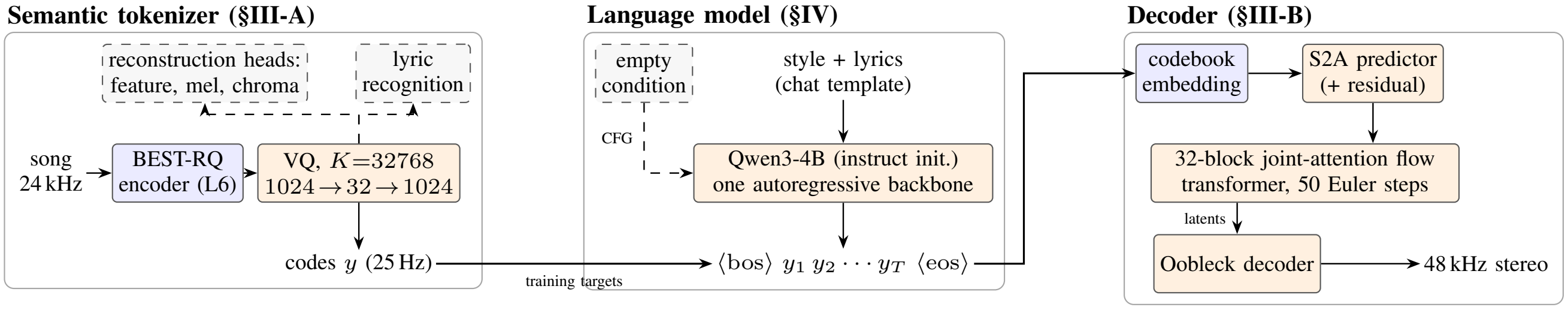
\begin{figure*}[t]
\centering
\begin{tikzpicture}[
    font=\scriptsize,
    blk/.style={draw=black!65, rounded corners=1.5pt, line width=0.4pt, align=center,
                minimum height=6.4mm, inner sep=2pt, fill=white},
    frozen/.style={blk, fill=blue!8},
    train/.style={blk, fill=orange!12},
    aux/.style={blk, dashed, fill=black!3},
    io/.style={align=center, inner sep=1pt},
    arr/.style={-{Stealth[length=1.5mm]}, line width=0.45pt},
    grp/.style={draw=black!35, rounded corners=3pt, line width=0.4pt, inner sep=3.5pt},
    ttl/.style={font=\footnotesize\bfseries, anchor=south west, inner sep=1pt},
  ]
  \node[aux] (rec) at (2.05, 1.55) {reconstruction heads:\\feature, mel, chroma};
  \node[aux] (lyr) at (4.35, 1.55) {lyric\\recognition};
  \node[io] (wav) at (0.35, 0.45) {song\\24\,kHz};
  \node[frozen] (enc) at (1.75, 0.45) {BEST-RQ\\encoder (L6)};
  \node[train] (vq) at (3.75, 0.45) {VQ, $K{=}32768$\\$1024\!\to\!32\!\to\!1024$};
  \node[io] (codes0) at (3.75, -0.55) {codes $y$ (25\,Hz)};
  \draw[arr] (wav) -- (enc); \draw[arr] (enc) -- (vq); \draw[arr] (vq) -- (codes0);
  \draw[arr, dashed] (vq.north) -- ++(0,0.32) -| (rec.south);
  \draw[arr, dashed] (vq.north) -- ++(0,0.32) -| (lyr.south);
  \node[grp, fit=(rec)(lyr)(wav)(enc)(vq)(codes0)] (g1) {};
  \node[ttl] at (g1.north west) {Semantic tokenizer (\S\ref{sec:semantic-tokenizer})};

  \node[io] (req) at (9.1, 1.55) {style + lyrics\\(chat template)};
  \node[aux] (unc) at (6.9, 1.55) {empty\\condition};
  \node[train, minimum width=33mm] (lm) at (9.1, 0.45) {Qwen3-4B (instruct init.)\\one autoregressive backbone};
  \node[io] (gen) at (9.1, -0.55) {$\bos\ y_1\,y_2\cdots y_T\ \eos$};
  \draw[arr] (req) -- (lm); \draw[arr] (lm) -- (gen);
  \draw[arr, dashed] (unc.south) |- node[pos=0.25, left, font=\tiny] {CFG} (lm.west);
  \node[grp, fit=(req)(unc)(lm)(gen)] (g2) {};
  \node[ttl] at (g2.north west) {Language model (\S\ref{sec:lm})};

  \node[frozen] (emb) at (12.95, 1.55) {codebook\\embedding};
  \node[train] (s2a) at (14.95, 1.55) {S2A predictor\\(+ residual)};
  \node[train, minimum width=34mm] (dit) at (14.2, 0.45) {32-block joint-attention flow\\transformer, 50 Euler steps};
  \node[train] (vae) at (13.45, -0.55) {Oobleck decoder};
  \node[io] (out) at (16.2, -0.55) {48\,kHz stereo};
  \draw[arr] (emb) -- (s2a); \draw[arr] (s2a.south) -- (s2a.south |- dit.north);
  \draw[arr] (vae.north |- dit.south) -- node[left, font=\tiny] {latents} (vae.north);
  \draw[arr] (vae) -- (out);
  \node[grp, fit=(emb)(s2a)(dit)(vae)(out)] (g3) {};
  \node[ttl] at (g3.north west) {Decoder (\S\ref{sec:decoder})};

  \draw[arr, line width=0.6pt] (codes0.east) -- node[below, font=\tiny] {training targets} (gen.west);
  \draw[arr, line width=0.6pt] (gen.east) -- ++(0.55,0) |- (emb.west);
\end{tikzpicture}
\caption{Overview of \sysname{}. \emph{Left:} the lyric-aware semantic tokenizer, whose auxiliary text and reconstruction heads are used only during training. \emph{Middle:} the language model generates codes from a chat-formatted request using autoregressive classifier-free guidance (CFG), after post-training with \method{}. \emph{Right:} the decoder adds a predicted acoustic residual to the code embeddings, integrates a rectified flow in overlapping 40-s windows, and renders 48-kHz stereo.}
\label{fig:overview}
\end{figure*}

\IEEEPARstart{A}{udio} tokenization sets both the fidelity a representation can support and the difficulty of generating it. A single codebook of size $K$ at $f$\,Hz has a nominal bitrate of $f\log_2 K$\,bits/s and requires approximately $fL$ predictions for $L$ seconds of audio. At comparable per-token capacity, higher rates offer finer temporal granularity and greater bandwidth, but lengthen the chain over which prediction errors accumulate~\cite{luo2026locodec,bengio2015scheduled,ranzato2016sequence}. Reducing the rate eases sequential modeling while potentially lowering the fidelity ceiling. The central difficulty is therefore to realize the quality afforded by an informative representation under long autoregressive rollout.

Music sharpens this tension: vocal articulation, instrumental attacks and overlapping musical lines must remain coordinated as sections develop over minutes~\cite{dhariwal2020jukebox,yuan2025yue,lei2026levo2}. Music reconstruction comparisons in SemantiCodec and OmniCodec illustrate the cost of stronger compression~\cite{liu2024semanticodec,hu2026omnicodec}. Existing generators distribute these demands across specialized predictors: LeVo~2 separates mixed semantic modeling from track-specific prediction, while HeartMuLa uses global and local decoders~\cite{lei2026levo2,yang2026heartmula}. This decomposition can complicate direct transfer of instruction-following behavior from a text large language model (LLM). A text encoder supplies linguistic features, but an instruct LLM has learned to turn a request into an autoregressive response; transferring that behavior across separate music predictors requires additional interfaces and objectives. Unified multimodal models instead keep language interpretation and generation in the same pretrained decoder~\cite{zhan2024anygpt,tian2025ualm}.

\sysname{} (Fig.~\ref{fig:overview}) follows a simple design: \emph{retain the temporal resolution of the music representation, keep instruction processing and code prediction in one pretrained LLM, and improve long-horizon generation through post-training}. A lyric-aware tokenizer represents mixed song audio at 25\,Hz, one code per 40-ms frame. An instruction-tuned Qwen3-4B~\cite{yang2025qwen3} reads chat-formatted lyrics, free-form directions and musical history to select the next code or ending. A flow-matching decoder renders 48-kHz stereo. The autoregressive interface is a single discrete stream, with no internal track-specific or residual-code predictor.

Retaining 25\,Hz places a substantial burden on that backbone: four minutes require 6{,}000 successive predictions. After training on a 7.2M-song corpus, the supervised model can still freeze on one code or fail to end. A frozen loop illustrates the gap between local predictability and successful generation: the next token becomes predictable while the song ceases to develop. Teacher forcing fits recorded continuations without teaching recovery from sampled mistakes. We therefore train on complete generated songs, holding the tokenizer, its rate, the waveform decoder and the autoregressive architecture fixed.

Choosing the supervision for these sampled continuations is critical. On-policy self-distillation (OPSD)~\cite{zhao2026self} has demonstrated efficient post-training in mathematical reasoning. It supplies dense feedback along the student's own trajectory, with a teacher that additionally sees reference information. This is an attractive way to guide individual decisions within a long song. Yet applying OPSD to our music model suppresses code repetition while disrupting normal continuation and stopping. Its failure here shifts our focus from the density of supervision to the space in which that supervision is expressed.

Our hypothesis is that musical content does not determine a unique code realization. Timing, rendering and acoustic variation can change token identities while retaining much of the musical content. A reference-informed teacher must therefore distinguish useful musical guidance from details specific to one realization. Our perturbation probes support this concern: small waveform changes and different decoder seeds can substantially alter codes while preserving similar audio embeddings. This motivates exploring a relational constraint that permits variation in code predictions.

We therefore explore \emph{how the model uses context} as the object of regularization. Attention describes relations between the current position and the lyrics, directions and preceding music; a policy can change its next-code probabilities while retaining useful context-allocation patterns. We compare rollout-time and updated attention on the same sampled trajectory, allowing code probabilities to adapt while regulating context allocation. The song-level advantage determines whether attention is drawn toward or pushed away from the rollout-time pattern. Context probes refine this choice: failed distillation already broadens attention, so simply maximizing its spread is insufficient.

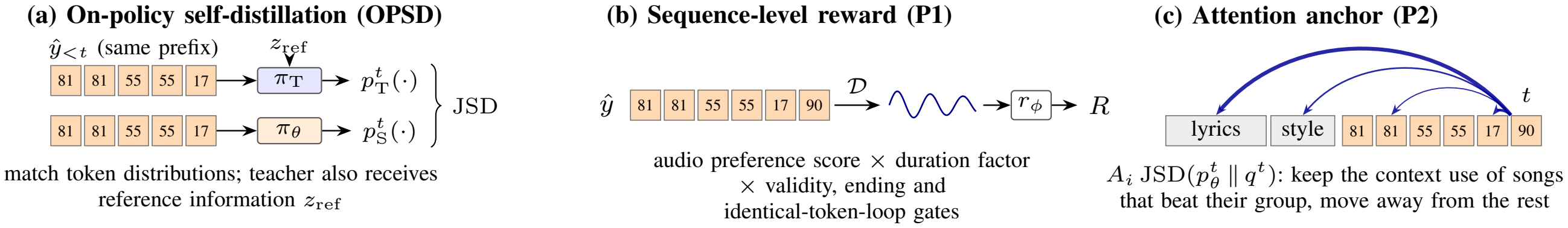
\begin{figure*}[t]
\centering
\begin{tikzpicture}[
    font=\footnotesize,
    tok/.style={minimum width=3.3mm, minimum height=3.3mm, inner sep=0pt, draw=black!55,
                line width=0.3pt, font=\fontsize{5}{5}\selectfont},
    ref/.style={tok, fill=blue!18},
    stu/.style={tok, fill=orange!30},
    ctx/.style={draw=black!55, fill=black!7, line width=0.3pt, minimum height=3.3mm,
                inner sep=1pt, font=\scriptsize},
    box/.style={draw=black!65, rounded corners=1pt, line width=0.4pt, inner sep=2pt,
                font=\scriptsize, align=center},
    note/.style={font=\scriptsize, align=center, text width=#1},
    arr/.style={-{Stealth[length=1.6mm]}, line width=0.45pt},
    panel/.style={font=\footnotesize\bfseries, anchor=west},
  ]
  \begin{scope}
    \node[panel] at (-0.35, 1.45) {(a) On-policy self-distillation (OPSD)};
    \node[font=\scriptsize] at (0.94, 1.10) {$\hat y_{<t}$ (same prefix)};
    \foreach \v [count=\i from 0] in {81,81,55,55,17} {
      \node[stu] (r\i) at (0.2+0.37*\i, 0.75) {\v};
    }
    \foreach \v [count=\i from 0] in {81,81,55,55,17} {
      \node[stu] (s\i) at (0.2+0.37*\i, 0.20) {\v};
    }
    \node[box, minimum width=7mm, fill=blue!10] (teacher) at (2.65, 0.75) {$\pi_{\mathrm T}$};
    \node[box, minimum width=7mm, fill=orange!15] (student) at (2.65, 0.20) {$\pi_\theta$};
    \node[font=\scriptsize] (reference) at (2.65, 1.13) {$z_{\mathrm{ref}}$};
    \draw[arr] (reference.south) -- (teacher.north);
    \draw[arr] (r4.east) -- (teacher.west);
    \draw[arr] (s4.east) -- (student.west);
    \node[font=\scriptsize] (pt) at (3.75, 0.75) {$p_{\mathrm T}^{t}(\cdot)$};
    \node[font=\scriptsize] (ps) at (3.75, 0.20) {$p_{\mathrm S}^{t}(\cdot)$};
    \draw[arr] (teacher.east) -- (pt.west);
    \draw[arr] (student.east) -- (ps.west);
    \draw[decorate, decoration={brace, amplitude=3pt}, line width=0.4pt]
      (4.20,0.93) -- (4.20,0.02)
      node[midway, right=3pt, font=\scriptsize] {$\JSD$};
    \node[note=4.9cm] at (1.9, -0.42)
      {match token distributions; teacher also receives\\reference information $z_{\mathrm{ref}}$};
  \end{scope}
  \begin{scope}[xshift=6.35cm]
    \node[panel] at (-0.35, 1.45) {(b) Sequence-level reward (P1)};
    \node[anchor=east] at (-0.02, 0.48) {$\hat y$};
    \foreach \v [count=\i from 0] in {81,81,55,55,17,90} { \node[stu] (b\i) at (0.2+0.37*\i, 0.48) {\v}; }
    \draw[arr] ($(b5.east)+(0.05,0)$) -- node[above,font=\scriptsize] {$\Dec$} ++(0.5,0);
    \draw[line width=0.5pt,blue!55!black]
      plot[domain=0:0.95,samples=60,smooth] ({\x+2.87},{0.48+0.16*sin(1000*\x)*exp(-0.6*\x)});
    \draw[arr] (3.9,0.48) -- ++(0.3,0) node[box,anchor=west] (rm) {$r_\phi$};
    \draw[arr] (rm.east) -- ++(0.28,0) node[anchor=west] {$R$};
    \node[note=4.6cm] at (2.35, -0.42)
      {audio preference score $\times$ duration factor\\$\times$ validity, ending and identical-token-loop gates};
  \end{scope}
  \begin{scope}[xshift=12.35cm]
    \node[panel] at (-0.35, 1.45) {(c) Attention anchor (P2)};
    \node[ctx, minimum width=11mm] (lyr) at (0.45, 0.2) {lyrics};
    \node[ctx, minimum width=7mm, right=0.4mm of lyr] (sty) {style};
    \foreach \v [count=\i from 0] in {81,81,55,55,17,90} { \node[stu] (c\i) at (2.0+0.37*\i, 0.2) {\v}; }
    \node[above=0.2mm of c5, font=\scriptsize] {$t$};
    \foreach \target/\w in {lyr/1.2, sty/0.5, c1/0.35, c4/0.8} {
      \draw[-{Stealth[length=1.2mm]}, blue!60!black, line width=\w pt, opacity=0.85]
        (c5.north west) to[out=130, in=50] (\target.north);
    }
    \node[note=5.2cm] at (1.75, -0.42)
      {$A_i\,\JSD(p^t_\theta\,\|\,q^t)$: keep the context use of songs\\that beat their group, move away from the rest};
  \end{scope}
\end{tikzpicture}
\caption{From fine-grained token targets to context-use constraints. (a)~OPSD matches next-token distributions on the same student-generated history; the teacher additionally receives reference information. (b)~Decoded-song rewards assess the outcome, with a duration factor and failure gates (P1). (c)~\method{} regulates attention over context positions on the same trajectory, allowing code predictions to change; the song's advantage determines the direction (P2).}
\label{fig:teaser}
\end{figure*}

These observations lead to \methodlong{} (\method{}) and two post-training principles (Fig.~\ref{fig:teaser}):
\begin{itemize}
  \item[\textbf{P1}] \emph{Evaluate decoded outcomes}: combine an audio-input preference reward with a duration factor and validity, ending and identical-token-loop gates.
  \item[\textbf{P2}] \emph{Regularize context usage}: regulate changes in how the policy attends to its request and musical history.
\end{itemize}
P1 uses group-relative policy optimization (GRPO)~\cite{shao2024deepseekmath}; P2 compares current and rollout-time attention on the same trajectory, with the divergence signed by its advantage. Neither requires another generation stage at inference.

Evaluation with SongEval~\cite{songEval2025}, SongBench~\cite{songBench2026}, Audiobox~\cite{audioBoxAesthetics2025} and diagnostic probes separates these effects: outcome-based training improves songs and nearly removes degeneration, while anchoring further raises all three scores and retains more text alignment and model behavior than unanchored optimization. In this matched comparison, a smaller loss of text--audio alignment accompanies higher evaluator scores rather than trading off against them.

Our contributions are:
\begin{itemize}
  \item \textbf{A unified song model built from a text LLM}: a single 25-Hz lyric-aware stream connects a pretrained instruct backbone to a waveform decoder, with released inference code and weights.
  \item \textbf{An empirical study of supervision granularity}: a distillation failure, code perturbations and context probes motivate regulating context usage while allowing variation in music-token predictions.
  \item \textbf{Post-training without a new generation hierarchy}: decoded-outcome optimization and an attention anchor, with local geometric analysis and controlled evidence that the anchor adds to song-quality gains and retains more alignment and model behavior.
\end{itemize}

\section{Related Work}
\label{sec:related}

\subsection{Representation Fidelity and Autoregressive Stability}

Acoustic codecs~\cite{zeghidour2021soundstream,defossez2023high,kumar2023high} use residual vector quantization to preserve waveform detail across multiple codebooks. Semantic tokenizers quantize self-supervised features~\cite{chiu2022self,li2024mert,zhu2025muq} and assign more reconstruction responsibility to a generative decoder, enabling rates below 1\,kbit/s~\cite{liu2024semanticodec,xu2024mucodec}. For autoregressive generation, bitrate and temporal horizon are distinct: frame rate determines the number of audio frames, while codebook and track scheduling determine how many sequential predictions the global model makes. MusicGen's delayed codebook prediction~\cite{copet2023simple}, for example, avoids serializing every codebook into that horizon.

SemantiCodec~\cite{liu2024semanticodec} improves reconstruction as its aggregate token rate increases; OmniCodec~\cite{hu2026omnicodec} reports lower music reconstruction error at 12.5 than at 6.25\,Hz, including a comparison at equal bitrate with different codebook counts. These results motivate preserving temporal detail alongside capacity per frame. Locodec~\cite{luo2026locodec} addresses the same tension for speech with 8-Hz, 768-dimensional continuous tokens and representation shaping; DiTAR~\cite{jia2025ditar} groups frames and delegates local prediction to diffusion.

\subsection{Architectures for Song Generation}

Song models distribute global structure, vocal--accompaniment coordination, and acoustic detail differently. Jukebox~\cite{dhariwal2020jukebox} uses a hierarchy of discrete representations. YuE~\cite{yuan2025yue} interleaves vocal and accompaniment codes at 50\,Hz in a standard autoregressive sequence, then predicts residual codebooks with a second model. SongGen~\cite{liu2025songgen} instead uses one autoregressive stage with delayed multi-codebook heads, comparing parallel and temporally interleaved track patterns. Thus, multiple codebooks do not necessarily multiply the global sequence length, whereas temporal track interleaving does.

LeVo and LeVo~2~\cite{lei2025levo,lei2026levo2} combine a mixed-token planner with a smaller autoregressive module that refines vocals and accompaniment in parallel, avoiding track interleaving's sequence expansion. HeartMuLa~\cite{yang2026heartmula} uses 12.5-Hz frames, a global model for the first codebook, and a local decoder for residual codes within each frame.

Our design prioritizes transfer of instruction-following behavior into music decisions. SongGen's frozen FLAN-T5 supplies text features, whereas retaining an instruct decoder places request interpretation and output generation in one pretrained model. This motivation connects to AnyGPT's unified discrete multimodal interface~\cite{zhan2024anygpt} and UALM's use of a pretrained Qwen to read text tokens and directly predict audio, without an external caption encoder~\cite{tian2025ualm}.

\subsection{Post-Training Autoregressive Generators}

Training on sampled histories addresses the mismatch between teacher forcing and generation~\cite{bengio2015scheduled,ranzato2016sequence}. On-policy distillation supplies teacher distributions on student samples~\cite{agarwal2024policy}. On-policy self-distillation (OPSD)~\cite{zhao2026self} uses a teacher view of the same model to provide dense token-level feedback: teacher and student evaluate the same generated prefix, while only the teacher receives privileged reference information. Its success in mathematical reasoning motivates our investigation of this approach for music generation.

Preference methods provide outcome-level supervision: RLHF~\cite{christiano2017deep,ouyang2022training} uses rewards, DPO~\cite{rafailov2023direct} learns from preference pairs, and GRPO~\cite{shao2024deepseekmath,guo2025deepseek} estimates within-group advantages. MusicRL~\cite{cideron2024musicrl} uses human and automatic rewards; LeVo~2~\cite{lei2026levo2} progressively applies supervised fine-tuning (SFT), offline DPO, and semi-online DPO. These precedents motivate post-training after music pretraining, while reward overoptimization~\cite{gao2023scaling} motivates examining reward generalization and the policy behavior preserved. Our attention anchor constrains context-position distributions rather than token probabilities.

\subsection{Attention as a Training Target}

Attention can transfer teacher information~\cite{zagoruyko2017paying}, encode alignments~\cite{liu2016neural}, or receive reinforcement objectives~\cite{li2026reinforced}. \method{} compares the current policy with its rollout-time attention on a shared trajectory, using the sequence advantage to select attraction or repulsion. Attention sinks~\cite{xiao2024efficient} and entropy collapse~\cite{zhai2023stabilizing} motivate context-distribution probes, but do not establish that attention preservation causes better music. We test this anchor through decoded-audio evaluation and fixed-input preservation measurements.

\section{Music Tokenization and Waveform Decoding}
\label{sec:tokenizer}

The representation connects a text LLM to full-song generation (Fig.~\ref{fig:overview}). We encode mixed audio as one stream of 25-Hz codes from a codebook of $K=32{,}768$ entries ($25\log_2 K=375$\,bits/s), without separating vocal and accompaniment sequences. This keeps the language model's task as single-token prediction, while a generative decoder supplies the acoustic detail needed for 48-kHz stereo. The 40-ms frame spacing retains temporal resolution in the sequence presented to the language model; the tokenizer's objectives determine which musical information each step carries.

\subsection{Lyric-Aware Semantic Tokenizer}
\label{sec:semantic-tokenizer}

\textbf{Encoder.} The tokenizer quantizes the sixth-conformer-layer features of a frozen self-supervised music encoder trained with the BEST-RQ objective~\cite{chiu2022self} (the publicly released encoder of~\cite{lei2025levo}): a 1024-dimensional frame every 40\,ms from 24-kHz mono audio.

\textbf{Quantizer.} A factorized vector quantizer projects each frame to 32 dimensions, selects the nearest of $K$ codewords and projects it back; the codebook is updated by exponential moving averages (decay 0.99, dead-code tolerance 200 steps).

\textbf{Objectives.} A 12-layer causal Transformer decoder reconstructs three targets from the dequantized frames: the encoder feature, a 128-bin log-mel spectrogram and a 12-bin chromagram, the last two at 100\,Hz (a linear layer expands each frame into four). The chromagram gives harmony and melody explicit weight. Reconstruction of mixed audio does not explicitly prioritize lyrical content; an auxiliary sequence-to-sequence decoder (12 layers, width 1024) therefore predicts the lyrics as multilingual subword tokens from the reconstruction decoder's hidden states (cross-entropy weight 0.1). The quantizer and decoders are trained jointly on 30-s excerpts of our 7.2M-song corpus (Section~\ref{sec:lm-stages}) for 30k steps with Adam~($\beta_1=0.9$, $\beta_2=0.95$, learning rate $10^{-4}$), with spectral and chroma weights 25, commitment weight 0.25 and feature weight 1.

\textbf{Acoustic teacher.} A second tokenizer of the same architecture without the lyric head, trained on 2.1M songs, supplies targets for the decoder's acoustic refinement (Section~\ref{sec:decoder}); the language model never sees its codes.

\subsection{Waveform Decoder}
\label{sec:decoder}

The semantic codes discard much acoustic detail---timbre, microdynamics, the exact spectral envelope---so the decoder is a conditional generative model, not an inverse quantizer.

\textbf{Conditioning.} Each code is embedded by the quantizer's codebook and output projection, giving $\bm e\in\mathbb{R}^{1024\times T}$. A small causal Transformer, the \emph{semantic-to-acoustic} (S2A) predictor (4 layers, width 1024, feed-forward width 2816; 47\,M parameters), predicts what the acoustic teacher would have encoded and adds it as a residual, $\bm c=\bm e+\mathrm{S2A}(\bm e)$; it is trained jointly with the decoder under cosine, $\ell_1$ and $\ell_2$ losses to the teacher's embedding.

\textbf{Flow-matching transformer.} The decoder predicts autoencoder latents $\bm x\in\mathbb{R}^{64\times T}$ at the 25-Hz code rate with a multimodal diffusion transformer~\cite{esser2024scaling,peebles2023scalable}: two streams, latents and conditioning, each with its own weights, are concatenated along time for a joint attention with rotary positions~\cite{su2024roformer} in each of 32 blocks of width 1024 with 16 heads (1.12\,B parameters); a timestep embedding plus the time-pooled conditioning drives adaptive layer-norm modulation. The model is trained with rectified flow~\cite{liu2023flow,lipman2023flow}: for data $\bm x_1$, noise $\bm x_0\sim\mathcal N(0,I)$ and $t$ drawn from a logit-normal distribution,
\begin{align}
\bm x_t&=\big(1-(1-\sigma_{\min})t\big)\bm x_0+t\,\bm x_1,\\
\mathcal L_{\mathrm{FM}}&=\big\|v_\psi(\bm x_t,t,\bm c)-\big(\bm x_1-(1-\sigma_{\min})\bm x_0\big)\big\|^2,
\end{align}
with $\sigma_{\min}=10^{-4}$ and latents whitened by per-channel statistics from the first $10^5$ training examples. With probability 0.5 a clean prefix of $T/8$ to $T/4$ frames replaces the noisy input and is down-weighted to 0.01 in the loss, teaching continuation from a known prefix; with probability 0.1 the conditioning is zeroed for classifier-free guidance~\cite{ho2022classifier}. The decoder is trained on 40-s windows of 950k high-fidelity songs for 19k steps (EMA weights), with codes extracted from randomly equalized audio and target latents from the original, so it learns to restore timbre.

\textbf{Autoencoder.} Latents are decoded by an 84\,M-parameter Oobleck autoencoder~\cite{evans2025stable}, whose $\times1920$ upsampling yields 48-kHz stereo: five transposed-convolution stages with strides $10,6,4,4,2$ and dilated residual units with Snake activations~\cite{ziyin2020neural,lee2023bigvgan}.

\textbf{Long-form decoding.} Songs longer than 40\,s are decoded in windows of $W=1000$ frames with hop 750, each after the first \emph{pinned} to the last 250 latent frames of its predecessor: at every Euler step the prefix is reset to its exact noisy value at the current time, so the new window continues the old one rather than merely starting near it. Rendered windows are crossfaded linearly over the 10-s overlap; shorter sequences are tiled cyclically to a full window and trimmed after decoding. Sampling uses 50 Euler steps at guidance scale 1.5.

\section{Language Model}
\label{sec:lm}

\subsection{Architecture}
\label{sec:lm-arch}

The generator retains the decoder-only backbone and initializes from the weights of instruction-tuned Qwen3-4B~\cite{yang2025qwen3}: 36 layers of width 2560 with grouped-query attention~\cite{ainslie2023gqa} and rotary positions~\cite{su2024roformer}. Instruction tokens and generated music share this backbone, so adapting request following and learning musical continuation use one autoregressive pathway. We extend the 151{,}669-entry text vocabulary with three music control tokens ($\bos$, $\eos$, padding) and the 32{,}768 codes. Let $\Vm$ denote the 32{,}769 \emph{music actions}: the codes and $\eos$.

\textbf{Request format.} A request is one user turn of the chat template---an instruction, a free-form ``musical direction'' (style description) and the complete lyrics with plain-text section labels---followed by an empty assistant reasoning block and $\bos$; the model then emits codes until $\eos$. Omitting the direction gives a lyrics-only request, empty lyrics an instrumental one, and a fixed short turn with neither is the unconditional request for guidance.

\subsection{Three-Stage Pretraining}
\label{sec:lm-stages}

In every stage, the music loss covers only the generated music, and packing never lets attention cross song boundaries. To support retention of language behavior, we use music:text token ratios of 90:10 in Stages~1--2 and 95:5 in Stage~3. Stage~1 uses a plain-text condition prefix; Stages~2 and~3, the chat format above. All stages use full-parameter BF16 training with AdamW (weight decay 0.1); Stages~2--3 use $\beta_1=0.9$, $\beta_2=0.98$ and $\epsilon=10^{-9}$.

\textbf{Stage~1: lyrics-conditioned continued pretraining.} Our corpus contains a diverse collection of 7.19M songs with vocals and multilingual lyrics, including licensed and public data consistent with industry practice. We split the corpus 7.15M/20k/20k into training, validation and test with no near-duplicate cluster crossing partitions. The training partition contains 39.5B music tokens; Stage~1 truncates songs to 8{,}192 tokens, retaining 98.8\% of all music tokens. Lyrics-conditioned and unconditional views are mixed 95/5\%. Training runs for 58k updates with global batch 32 and peak learning rate $2\times10^{-4}$, stopping in the stable phase of a warmup-stable-decay schedule~\cite{hu2024minicpm}.

\textbf{Stage~2: multi-condition continued pretraining.} Stage~2 keeps the 5.63M songs with complete lyrics, a tempo annotation and at least four of five tag families (language, genre, mood, voice, instrumentation). Each training song is deterministically assigned one of four \emph{views}: all conditions, lyrics plus a random nonempty proper subset of the metadata, lyrics only, and unconditional. These views are mixed 50/28/20/2\%; partial views drop whole fields, never words, training the model to follow any subset of controls. The training subset contains 5.59M songs and 31.0B music tokens. Keeping the 8{,}192-token context, Stage~2 runs for just under one pass: 81k updates with global batch 64 and cosine decay from a peak learning rate of $2\times10^{-5}$.

\textbf{Stage~3: supervised fine-tuning (SFT).} Stage~3 trains on 0.33M songs (1.98B music tokens) curated for production quality, each with a free-form style description and, unless instrumental, complete lyrics; its instrumental tracks, absent from pretraining, teach instrumental requests. Songs that do not fit the 16{,}384-token context are dropped, not truncated, so every $\eos$ the model sees marks a real ending. Mixing the four views 78/10/7/5\%, we train for about 1.07 passes, or 4.8k updates, with global batch 32 and a warmup-stable-decay schedule at peak learning rate $2\times10^{-5}$. This final supervised model is the common starting point of the controlled post-training experiments. The motivating diagnostics of Section~\ref{sec:analysis} use a separate Stage-3 development model; those diagnostics are not mixed with the final-model comparison.

\subsection{Decoding with Autoregressive Guidance}
\label{sec:lm-cfg}

At inference we apply classifier-free guidance~\cite{sanchez2023stay}: every song runs as two branches, the full and the unconditional request. At each step their logits over $\Vm$ are combined as $\bm\ell=\bm\ell_u+s(\bm\ell_c-\bm\ell_u)$, one action is sampled from $\mathrm{softmax}(\bm\ell/\tau)$ and appended to \emph{both} histories, so that $\bm\ell_c-\bm\ell_u$ keeps measuring the condition's effect. We use $\tau=0.9$ without truncation and $s=1.5$. The 16{,}384-token context, request included, allows nearly eleven minutes of music; the request carries no length target.

\section{Music Tokens and Long-Horizon Post-Training}
\label{sec:analysis}

At 25\,Hz, each minute of music requires 1{,}500 successive predictions, with sampled errors becoming part of the history for later decisions. We now examine the modeling failures that remain after supervised adaptation, then the signals needed to improve them without changing the architecture. The development diagnostics use an earlier Stage-3 model (Section~\ref{sec:lm-stages}); the final-model comparison is reported separately in Section~\ref{sec:results}. All diagnostic generations stop at a sampled $\eos$ or the end of the 16K context, without a target duration, minimum length, forced ending, repetition penalty or loop detector.

\subsection{Error Accumulation}
\label{sec:failure}

\begin{figure*}[t]
\centering
\includegraphics[width=\textwidth]{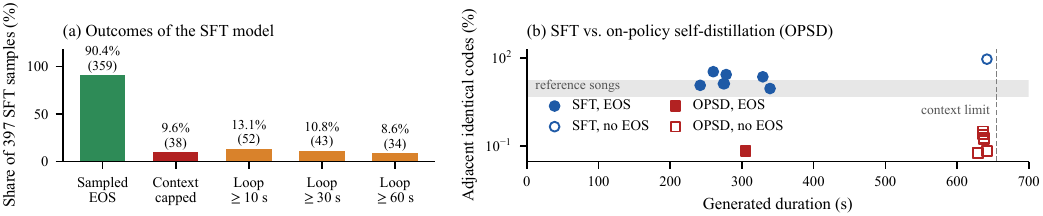}
\caption{Development diagnostics. (a)~Outcomes of 397 free generations from 100 English prompts, with guidance $s=1$. (b)~Four development prompts, two seeds each, before (circles) and after (squares) OPSD. Filled markers end with a sampled $\eos$; hollow markers reach the context limit. The gray band is the adjacent-code repetition rate of the reference songs (4.9--17.7\%).}
\label{fig:failure}
\end{figure*}

We sampled the development model without guidance ($s=1$), four times on each of 100 English prompts. Among the 397 available generations, 9.6\% reached the context limit and 13.1\% held an identical code for at least 10\,s; 8.6\% did so for at least a minute (Fig.~\ref{fig:failure}(a)). These are failures of generation rather than repeated musical sections: a repeated chorus contains changing codes, whereas these runs freeze on one code.

Once a loop starts, the history itself can sustain it until the remaining context is consumed. The clearest example in Fig.~\ref{fig:failure}(b) held one code for 240.9\,s, had 91.8\% identical adjacent code pairs, and never sampled an end token. Teacher-forced training conditions on recorded songs rather than these self-generated histories~\cite{bengio2015scheduled,ranzato2016sequence}. It can fit the recorded continuations while leaving the model unable to recover from its own errors. Post-training should therefore expose the policy to its own full-length generations, including its stopping decisions.

These observations distinguish local predictability from successful continuation. A frozen run can become easy to predict from its own recent history while failing to develop or end. A useful training signal must therefore assess the trajectory, including what happens after an error; fitting the next code on recorded histories does not test that recovery.

\subsection{Fine-Grained Supervision: Promise and Failure}
\label{sec:opsd}

On-policy self-distillation (OPSD) provides dense teacher feedback on a model's own trajectories and has demonstrated effective post-training in mathematical reasoning~\cite{zhao2026self}. We apply this approach to music. Given request $x$, the student samples $\hat y$; the teacher additionally receives reference information $z_{\mathrm{ref}}$. At step $t$, the student distribution is $p^t_{\mathrm S}=\pi_\theta(\cdot\mid x,\hat y_{<t})$ and the teacher distribution is $p^t_{\mathrm T}=\pi_{\mathrm T}(\cdot\mid x,z_{\mathrm{ref}},\hat y_{<t})$. Both read the same generated prefix. We minimize
\begin{equation}
\mathcal L_{\mathrm{OPSD}}(\theta)=\E_{\hat y}\!\left[\frac1T\sum_{t=1}^{T}\JSD_\beta\!\Big(p^t_{\mathrm S}\,\Big\|\,\operatorname{sg}[p^t_{\mathrm T}]\Big)\right],
\label{eq:opsd}
\end{equation}
where $T=|\hat y|$, $\operatorname{sg}$ stops gradients through the teacher target, and $\JSD_\beta$ is the generalized Jensen--Shannon divergence~\cite{agarwal2024policy} with $\beta=0.5$. Both distributions are restricted to the music actions $\Vm$. We trained for 100 updates with learning rate $10^{-5}$, batch 64 and temperature 0.9. Training rollouts used a reference-length generation budget; evaluation remained free-running.

\begin{table}[t]
\centering
\caption{Development Diagnostics on Four Prompts, Two Seeds Each}
\label{tab:opsd}
\setlength{\tabcolsep}{3pt}
\begin{tabular}{@{}l c c@{}}
\toprule
 & Dev.\ SFT & + OPSD \\
\midrule
Sampled $\eos$ & 7/8 & 1/8 \\
Mean duration (s) & 330 & 594 \\
Adjacent identical codes (\%) & 18.2 & 0.13 \\
Longest identical run (s) & 1.58 & 0.12 \\
Loop $\geq$10\,s & 1/8 & 0/8 \\
\bottomrule
\end{tabular}
\\[2pt]
{\footnotesize Same development SFT, requests and seeds. Adjacent repetition and longest run are medians. Reference durations average 263\,s; their adjacent repetition rates range from 4.9\% to 17.7\%.}
\end{table}

Distillation suppressed code repetition but disrupted the sequence statistics (Table~\ref{tab:opsd}). Only one of eight songs ended, and adjacent-code repetition fell to a median of 0.13\%, far below the reference range. Its loss started at 0.689\,nats, close to the upper bound $\ln2$, and fell only to 0.654. The same checkpoint on all 500 held-out requests left 74\% of songs unfinished; its reference negative log-likelihood (NLL) rose from 3.281 to 6.566\,nats and its predictive entropy from 3.25 to 8.48\,nats, toward the 10.40\,nats of a uniform distribution over $\Vm$. These fixed-reference probes confirm substantial policy drift rather than an isolated sampling failure.

The result shows that dense supervision alone does not ensure reliable continuation in this setting. Our hypothesis concerns the information expressed by music-token targets. A reference-informed teacher must turn one recorded realization into useful feedback for another developing performance. If its code probabilities emphasize realization-specific timing or acoustics, their precision need not translate into better musical decisions.

The shared-history formulation makes this a question about how effectively reference information guides predictions in the music-code space. The observed failure does not establish its cause or imply that OPSD generally fails. We next test the narrower premise that code identity is sensitive to musical realization.

\subsection{Testing the Representation Hypothesis}
\label{sec:ambiguity}

To examine this hypothesis, we test whether token identities remain stable when audio-level features remain similar. The codebook's marginal entropy is 10.30\,nats, close to the uniform value 10.40; the final SFT model's reference NLL is 3.28\,nats and top-1 accuracy 27.8\%. These statistics alone cannot distinguish modeling error from representational ambiguity. We therefore test code stability under waveform perturbations and stochastic decoding (Table~\ref{tab:ambiguity}).

\begin{table}[t]
\centering
\caption{Sensitivity of Codes and Audio Embeddings}
\label{tab:ambiguity}
\setlength{\tabcolsep}{3pt}
\begin{tabular}{@{}l c c@{}}
\toprule
Audio transformation & Codes unchanged (\%) & Audio similarity \\
\midrule
Time shift 10\,ms & 43.4 & 0.987 \\
Time shift 20\,ms (half a frame) & 23.7 & 0.977 \\
Gain $-3$ / $+3$\,dB & 54.4 / 70.9 & 0.991 / 0.993 \\
MP3 re-encoding (${\approx}$90\,kbit/s) & 78.1 & 0.819 \\
Decode $\to$ re-encode & 35.8 & 0.884 \\
Two decoder seeds & 28.9 & 0.954 \\
\midrule
Two different songs & 0.01 & 0.448 \\
\bottomrule
\end{tabular}
\\[2pt]
{\footnotesize Means over 100 held-out songs, using 60-s excerpts. Codes are compared at the same frame index without alignment search. Audio similarity is the mean cosine similarity of corresponding 10-s CLAP embeddings~\cite{wu2023large}. The round trip averages two decoder seeds; the next row compares their outputs with each other.}
\end{table}

\textbf{Protocol.} We take the first 100 reference recordings in the fixed test order that last at least 95\,s, and use their 30--90\,s excerpts. A delay prepends 10 or 20\,ms of zeros and trims the end; gain changes are rescaled when necessary to avoid clipping. MP3 re-encoding uses approximately 90\,kbit/s. For the round trip, the frozen decoder renders each code stream with two seeds using the same settings as generation, and the resulting 16-bit waveforms are encoded again. Audio similarity averages the cosine similarity of corresponding unit-normalized CLAP embeddings over six 10-s windows. The different-song baseline pairs each recording with the next one in the list. Re-encoding an unchanged input reproduces every code, confirming that the tokenizer is deterministic.

\textbf{Result.} A half-frame shift preserves only 23.7\% of the codes while retaining an audio-embedding similarity of 0.977. MP3 re-encoding yields a lower embedding similarity, 0.819, yet keeps 78.1\% of the codes. The two decoder seeds yield similar embeddings (0.954) but only 28.9\% agreement after re-encoding. Thus exact code agreement is sensitive to sub-frame timing and realization, and is not ordered like the audio similarity. CLAP is a representation-level proxy rather than a test of perceptual equivalence, but these measurements show that exact token identity can change substantially while CLAP-level audio similarity stays high.

These results support the premise that similar musical content can occupy different locations in code space: token agreement and audio similarity do not provide interchangeable targets. They do not establish perceptual equivalence or isolate the cause of the distillation failure. The design question is consequently which structure can be regulated while leaving the particular code realization free. We investigate the model's allocation of attention across its request and musical history, a constraint on context-position relationships.

\subsection{From Token Targets to Context Usage}
\label{sec:context-failure}

An attention constraint still needs to distinguish useful context usage from unhelpful changes. Table~\ref{tab:context-insights} examines this choice through two exploratory probes. Panel~(a) follows the development model's first identical-code run of at least 10\,s, restricted to onsets in the fourth 10-s block or later. At each elapsed song time, it compares attention shares against non-looping generations, excluding the first context position and requiring at least 20 controls. Recent music receives progressively less relative attention before the loop, while the non-lyric request receives more.

\begin{table*}[t]
\centering
\caption{Exploratory Evidence on Context Usage}
\label{tab:context-insights}
\setlength{\tabcolsep}{7pt}
\begin{tabular}{@{}l c c c@{}}
\toprule
\multicolumn{4}{@{}l}{\textbf{(a) Attention around loop onset: development SFT generations, guidance $s=1$}} \\
Time to onset & Eligible loops & Recent music $\Delta$ (pp) [95\% CI] & Non-lyric request $\Delta$ (pp) [95\% CI] \\
\midrule
20--30\,s before & 48 & $-0.8$ [$-1.5$, $-0.2$] & $+1.1$ [$+0.3$, $+1.9$] \\
10--20\,s before & 48 & $-1.7$ [$-2.6$, $-0.8$] & $+1.8$ [$+0.9$, $+2.6$] \\
0--10\,s before & 48 & $-2.3$ [$-3.2$, $-1.4$] & $+2.4$ [$+1.5$, $+3.2$] \\
Onset block & 47 & $-4.2$ [$-5.2$, $-3.2$] & $+3.3$ [$+2.4$, $+4.2$] \\
\midrule
\multicolumn{4}{@{}l}{\textbf{(b) Effect of OPSD: the same 500 teacher-forced reference songs}} \\
Measure & Development SFT & + OPSD & OPSD $-$ SFT [95\% CI] \\
\midrule
Context entropy (nats) & 3.302 & 3.937 & $+0.6346$ [$+0.6154$, $+0.6534$] \\
Lyrics (\% of non-sink context) & 12.23 & 4.45 & $-7.774$ [$-7.872$, $-7.676$] pp \\
Reference NLL (song mean, nats) & 3.2939 & 6.5788 & $+3.285$ [$+3.214$, $+3.357$] \\
\bottomrule
\end{tabular}
\\[2pt]
{\footnotesize Both panels use the development SFT, distinct from the final model in Section~\ref{sec:results}. (a)~Differences in percentage points (pp) from non-looping songs at the same song time; recent music is the last 10\,s. Shares exclude the first context position. Intervals bootstrap eligible loop generations (2{,}000 resamples). (b)~Means and paired intervals over 500 reference songs. Context entropy includes the first position; lyric share excludes it. NLL averages per-song means, unlike the token-weighted values in Section~\ref{sec:opsd}. Neither panel estimates variation across training seeds.}
\end{table*}

Panel~(a) challenges the intuition that repetition must be preceded by increased attention to the most recent outputs: here, their relative share decreases before the loop. This observational comparison does not establish a cause or a corrective attention target. It suggests examining the balance between request and musical history, alongside the token probabilities that immediately produce the loop.

Panel~(b) shows that broader attention is not automatically better. OPSD increases context entropy while reducing the relative attention to lyrics and approximately doubling reference NLL. The same checkpoint also fails to end on 74\% of the 500 requests (Section~\ref{sec:opsd}). The two diagnostics therefore motivate preserving useful context allocation rather than simply maximizing attention entropy.

\subsection{Design Principles}
\label{sec:principles}

\textbf{P1: Evaluate decoded outcomes.} A Bradley--Terry preference model scores the audio rendered from a complete generated song, $r_\phi(\Dec(y))$. Its feedback assesses the rendered outcome rather than agreement with a next-code target, without requiring identical scores for different realizations. Ending and identical-token-loop gates handle explicit failures; a duration factor discourages excessive length deviations. Evaluating the music must go beyond these rules and the optimized reward.

\textbf{P2: Regularize context usage.} The distillation experiment motivates reconsidering the object of constraint; the representation probes suggest permitting alternative code realizations. We choose attention distributions over context positions as a candidate: they describe how the generator draws on its request and musical history while leaving its next-code distribution unconstrained by a reference target. Current and rollout-time policies are compared on the same sampled trajectory.

Our hypothesis is that this relational constraint can preserve useful conditioning while song-level rewards improve the generated outcome. Attention remains computed from tokens; it is not assumed to be invariant across realizations or to encode musical semantics by itself. The diagnostics motivate exploring attention, but do not establish its superiority to every token-level objective or teacher configuration. Section~\ref{sec:method} formalizes the candidate, and the matched-reward comparison tests its effects on the evaluator scores, text--audio alignment, context usage and reference likelihood.

\section{\methodlong{}}
\label{sec:method}

\method{} combines outcome optimization to improve generated songs (P1) with an attention anchor to retain useful context allocation (P2). The generator architecture and frozen waveform decoder remain unchanged. We optimize the composite song-level reward with a group-relative policy objective and regularize attention rather than action probabilities. Both the reward and anchor are used only during training; inference follows Section~\ref{sec:lm-cfg}. Algorithm~\ref{alg:aapo} summarizes one rollout batch and its policy updates.

\begin{algorithm}[t]
\caption{One \method{} rollout batch with $\mu$ policy updates}
\label{alg:aapo}
\begin{algorithmic}[1]
\Require policy $\pi_\theta$, frozen decoder $\Dec$ and reward model $r_\phi$, requests $\{x_b\}_{b=1}^{B}$ with reference durations $\ell^*(x_b)$
\State $\theta_{\mathrm{old}}\gets\theta$
\For{each request $x$}
  \State sample $y_1,\dots,y_G\sim\pi_{\theta_{\mathrm{old}}}(\cdot\mid x)$ with $s=1$, $\tau=0.9$
  \State cache $\log\pi_{\theta_{\mathrm{old}}}(y_{i,t}\mid\cdot)$ and last-layer queries/keys
  \State $R_i\gets0$ if any gate fails; otherwise decode, score and apply $D$ as in (\ref{eq:reward})
  \State $A_i\gets(R_i-\bar R)/(\sigma_R+\varepsilon)$ \Comment{$A_i=0$ if $\sigma_R=0$}
\EndFor
\For{epoch $=1,\dots,\mu$}
  \State recompute $\rho_{i,t}$, $p^{i,t}_\theta$ and $q^{i,t}$ (chunked)
  \State $\theta\gets\theta-\eta\nabla_\theta\big(\mathcal L_{\mathrm{PG}}+\lambda\mathcal L_{\mathrm{attn}}\big)$
\EndFor
\end{algorithmic}
\end{algorithm}

\subsection{Policy and Rollouts}

We write $\pi_\theta(a\mid x,y_{<t})$ for the rollout distribution over music actions $a\in\Vm$ at temperature 0.9; probabilities in the surrogate below refer to this distribution. Rollouts sample the conditional branch alone (guidance scale $s=1$), avoiding the additional conditional--unconditional logit combination used at inference. For each request $x$ we draw a group of $G$ songs $y_1,\dots,y_G\sim\pi_{\theta_{\mathrm{old}}}(\cdot\mid x)$. Each song may use the whole remaining context, $16{,}384$ tokens minus the request.

\subsection{Composite Song-Level Reward}
\label{sec:reward}

We train a Qwen2-Audio-7B~\cite{chu2024qwen2audio} reward model with the Bradley--Terry loss $-\log\sigma(s_\phi(a^+)-s_\phi(a^-))$ on preferred/rejected song-audio pairs $(a^+,a^-)$, where $s_\phi$ is a scalar score and $\sigma$ the logistic function. During policy training, this frozen model scores decoded music $a=\Dec(y)$. Its reward $r_\phi(a)$ is multiplied by a duration factor $D$ and three binary gates:
\begin{equation}
R(x,y)=g_{\mathrm{val}}(y)\,g_{\mathrm{eos}}(y)\,g_{\mathrm{loop}}(y)\;r_\phi(\Dec(y))\;D(\kappa),
\label{eq:reward}
\end{equation}
where $\kappa=\ell(y)/\ell^*(x)$ is the ratio of generated to reference duration. The gates enforce:
\begin{itemize}
\item $g_{\mathrm{eos}}(y)=1$ iff the song ends with a \emph{sampled} $\eos$ within its budget. A song that exhausts the context receives zero; no $\eos$ is appended on the model's behalf.
\item $g_{\mathrm{loop}}(y)=0$ iff $y$ contains a run of at least 500 consecutive occurrences of the \emph{same music token} (20\,s at 25\,Hz), making the total reward zero regardless of the model score. Repeated choruses or melodies do not trigger this gate unless they contain such a run.
\item $g_{\mathrm{val}}(y)=0$ for songs with fewer than two codes.
\end{itemize}
The duration factor is
\begin{equation}
D(\kappa)=\exp\!\left[-\big(\max(0,|\ln\kappa|-\ln 1.25)\big)^2\right].
\label{eq:duration-reward}
\end{equation}
It equals one for durations within 80--125\% of the paired ground-truth song and decreases smoothly outside. Ground-truth duration is used only for training-time scoring; inference requires no specified duration. A completed song with positive reward is preferred to a zero-reward unfinished song. The duration factor discourages satisfying the end-token gate by ending too early, without fixing the generated duration (Section~\ref{sec:posttrain}).

\subsection{Group-Relative Policy Optimization}

Rewards are normalized within the group, $A_i=(R_i-\bar R)/(\sigma_R+\varepsilon)$, and a group with $\sigma_R=0$ contributes no gradient. The policy loss is the clipped surrogate~\cite{schulman2017proximal,shao2024deepseekmath} averaged over the tokens of each song and then over the group:
\begin{equation}
\mathcal L_{\mathrm{PG}}(\theta)=-\frac1G\sum_{i=1}^G\frac1{|y_i|}\sum_{t=1}^{|y_i|}\min\!\big(\rho_{i,t}A_i,\ \bar\rho_{i,t}A_i\big),
\label{eq:pg}
\end{equation}
where $\rho_{i,t}=\pi_\theta(y_{i,t}\mid x,y_{i,<t})/\pi_{\theta_{\mathrm{old}}}(y_{i,t}\mid x,y_{i,<t})$, $\bar\rho_{i,t}=\mathrm{clip}(\rho_{i,t},1-c,1+c)$ and $c=0.2$. The sum includes the final $\eos$, so the decision to stop is itself reinforced.

We regularize attention allocation instead of adding a token-level KL penalty toward the initial policy. This tests whether conditioning can be retained while code probabilities adapt to the song-level reward. The matched comparison isolates the attention term; it does not establish superiority over a tuned shared-history token KL penalty (Section~\ref{sec:discussion}).

\subsection{The Attention Anchor}
\label{sec:anchor}

\textbf{Context distribution.} Let $\alpha^{(h)}_{t,j}(\theta)$ be the post-softmax attention of head $h$ in the last Transformer layer, from generated position $t$ to position $j\le t$, computed on the conditional branch. We average over the $H$ heads, remove the self-position and renormalize over the strict past:
\begin{equation}
p^{t}_\theta(j)=\frac{\bar\alpha_{t,j}}{\sum_{k<t}\bar\alpha_{t,k}},\quad j<t,\qquad \bar\alpha_{t,j}=\frac1H\sum_{h=1}^H\alpha^{(h)}_{t,j}.
\label{eq:context}
\end{equation}
The support of $p^t_\theta$ spans the whole request (template, style description, lyrics) and every earlier code. It describes context allocation at response position $t$; removing the self-key does not remove the current token from the query state.

\textbf{Anchor.} For each rollout $y_i$ we take the context distributions of the sampling policy on that same trajectory, $q^{i,t}=p^{i,t}_{\theta_{\mathrm{old}}}$, and hold them fixed. The attention objective is
\begin{equation}
\mathcal L_{\mathrm{attn}}(\theta)=\frac1G\sum_{i=1}^G A_i\,\frac1{|y_i|}\sum_{t=1}^{|y_i|}\JSD\!\big(p^{i,t}_\theta\,\big\|\,q^{i,t}\big),
\label{eq:attn}
\end{equation}
with the Jensen--Shannon divergence, which is symmetric, bounded by $\ln 2$ and finite even when supports differ. The full objective is
\begin{equation}
\mathcal L(\theta)=\mathcal L_{\mathrm{PG}}(\theta)+\lambda\,\mathcal L_{\mathrm{attn}}(\theta),\qquad \lambda=0.5.
\label{eq:total}
\end{equation}
The batch objective averages these request-group losses over its $B$ requests.

\textbf{The sign.} For a song that beat its group ($A_i>0$), minimizing (\ref{eq:attn}) pulls every position's context distribution back toward the one the model used while producing it: whatever the update does to the token probabilities, it should not change how the model used its lyrics and history on a song that worked. For a song that fell short ($A_i<0$), the same term pushes the context distribution away from the pattern that produced it. The anchor has no preference of its own; its direction comes entirely from the sequence-level outcome. A trajectory with zero advantage contributes nothing, while a song zeroed by a gate in a group where others scored contributes a repelling force.

\textbf{Local geometry in attention space.}

\begin{proposition}\label{prop:anchor}
Fix the rollout-time context distribution $q$ with full support on the strict past and let $p=q+\bm\delta$ with $\sum_j\delta_j=0$. Then
\begin{equation}
\frac{\partial\,\JSD(p\,\|\,q)}{\partial p_j}=\frac12\ln\frac{2p_j}{p_j+q_j},
\label{eq:grad}
\end{equation}
which vanishes at $p=q$, and
\begin{equation}
\JSD(p\,\|\,q)=\frac18\sum_j\frac{\delta_j^2}{q_j}+O(\|\bm\delta\|^3)=\frac14\,\KL(p\,\|\,q)+O(\|\bm\delta\|^3).
\label{eq:quad}
\end{equation}
\end{proposition}
\begin{IEEEproof}
Write $\JSD(p\|q)=\frac12\KL(p\|m)+\frac12\KL(q\|m)$ with $m=\frac12(p+q)$. Since $p_j+q_j=2m_j$, its derivative with respect to $p_j$ is $\frac12\big(\ln\frac{p_j}{m_j}+1\big)-\frac14\,\frac{p_j+q_j}{m_j}=\frac12\ln\frac{p_j}{m_j}$, which is (\ref{eq:grad}). Expanding $\ln(1+x)$ to second order around $p=q$ gives (\ref{eq:quad}); $\KL(p\|q)$ has the same quadratic form with coefficient $\frac12$.
\end{IEEEproof}

The quadratic form $\sum_j\delta_j^2/q_j$ is the Fisher--Rao metric of the context distribution. Proposition~\ref{prop:anchor} gives the positive-advantage terms a local KL-like penalty on context allocation; negative-advantage terms reverse its sign. This is a soft regularizer, without a hard trust-region constraint. On a fresh rollout batch, the current and sampling policies coincide, so the anchor gradient vanishes. With $\mu=2$ optimization epochs per batch, the first step follows the policy gradient; on the second, the anchor attracts or repels attention according to $A_i$. The local expansion characterizes the loss geometry, not its gradient magnitude relative to the policy term.

\textbf{Why attention rather than token targets.} The anchor remains position-wise, but changes the object of constraint: a distribution over \emph{context positions} describes attention allocation across lyrics and musical history, whereas an action distribution specifies probabilities over \emph{codes}. This permits changes in code probabilities while regulating context use. Both policies read the same sampled trajectory; their context-position distributions, rather than teacher action probabilities, define the target. Read from the last layer, the anchor's gradient still reaches every earlier layer.

\subsection{Implementation}

Rollouts are generated with a paged inference engine~\cite{kwon2023efficient}. Computing (\ref{eq:context}) for a 6{,}000-step song would require a $T\times T$ last-layer attention map, which we never materialize: the forward pass that computes the sampling policy's log-probabilities caches its last-layer rotary-encoded queries and keys in host memory, and the update recomputes $q$ and $p_\theta$ in query chunks, checkpointing $p_\theta$. The cost remains quadratic in length, but peak memory is bounded by the chunk size. Eight accelerators each generate one member of every group ($G=8$); Section~\ref{sec:implementation} gives the optimizer and sampling settings. Songs passing all gates are rendered by the frozen waveform decoder with 50 integration steps and decoder guidance 1.5 before reward scoring.

\section{Experimental Setup}
\label{sec:setup}

\subsection{Data and Systems}

\textbf{Post-training requests.} Rollout requests are sampled from 14{,}600 multilingual requests from the fine-tuning distribution. Each is paired with its reference song's duration for the duration factor in (\ref{eq:reward}); reference audio is never used in reward-based post-training. The 120-update experiment consumes 480 requests, with eight sampled songs per request and two optimization epochs per rollout batch, for 3{,}840 rollouts.

\textbf{Test requests.} The main benchmark contains 500 held-out requests, 452 in English and 48 in Chinese, selected from pre-existing test partitions with exact and lyric-line near-duplicate checks against all training data. Lyrics were manually reviewed; section labels were normalized and production directions moved to the style description. All systems receive the same sung words and musical conditions, adapted only in syntax to their request format. Each request has a reference recording, which no evaluated system sees. Reference durations are not supplied at generation time. Every system contributes one song per request, and every output is retained, including outputs reaching a length limit.

\textbf{Controlled comparison.} We compare the final supervised model of Section~\ref{sec:lm-stages} (SFT), that model after 120 GRPO updates with $\lambda=0$, and that model after 120 \method{} updates with $\lambda=0.5$. The two post-trained variants share initialization, requests, rollout settings, composite song-level reward, optimizer settings and update count; their objective differs only in the attention anchor. Both omit a token-level KL penalty toward the initial policy. GRPO below therefore denotes this matched control, not a separately tuned KL-regularized recipe. \sysname{} is the released \method{} checkpoint. The earlier Stage-3 model used in the development diagnostics of Section~\ref{sec:analysis} is distinct from this common initialization.

\textbf{Open systems.} We also evaluate HeartMuLa (3B)~\cite{yang2026heartmula}, ACE-Step~1.5~\cite{gong2025acestep}, MiniMax-Music3~\cite{minimax2026music}, LeVo~2~\cite{lei2026levo2} and YuE2 (3B)~\cite{yue2release}. Each uses its official release, recommended generation settings and native stopping behavior on the common requests. This comparison evaluates complete systems, including their different tokenizers, decoders and generation mechanisms. It complements the controlled comparison, which isolates the anchor within one system.

\subsection{Music-Quality Evaluation}

The primary outcomes are SongEval~\cite{songEval2025}, SongBench~\cite{songBench2026} and Audiobox Aesthetics~\cite{audioBoxAesthetics2025} scores on the generated audio. Every system is scored under the same conditions within each evaluator. We retain the evaluators' native scales and report them separately: a point on one scale is not interchangeable with a point on another. For each evaluator, the aggregate is the unweighted mean of its dimension scores, averaged over the 500 requests.

SongEval uses a 1--5 scale for overall coherence, memorability, vocal breathing and phrasing naturalness, structural clarity, and overall musicality. SongBench uses a 1--10 scale for melody, arrangement, musicality, vocals, instrumentals, mixing and structure. Audiobox uses a 1--10 scale for content enjoyment, content usefulness, production complexity and production quality. Its aggregate is an aesthetic summary: production complexity describes the audio and is not intrinsically a quality preference. We do not combine these evaluators into one ranking. Evaluation is automatic, so the results reflect these evaluators' judgments rather than a human listening preference.

\textbf{Secondary diagnostics.} Text--audio alignment is the cosine similarity between the music-CLAP~\cite{wu2023large} text embedding of the style description and the mean of unit-normalized audio embeddings of consecutive 10-s windows. A final partial window of at least 5\,s is repeated to fill 10\,s; a shorter remainder is dropped. One 0.2-s GRPO output has no eligible window, so GRPO's CLAP mean uses 499 songs and comparisons involving it use the common requests. CLAP measures adherence to the musical description, separately from the primary scores.

For our variants, a song is degenerate if it has no sampled $\eos$ or contains an identical-code run of at least 250 frames (10\,s at 25\,Hz). This evaluation threshold is stricter than the 500-frame loop gate in training. We report both failure counts. For open systems we report only unfinished outputs, since their code sequences are not directly comparable: native frame limits identify these outputs for HeartMuLa and MiniMax-Music3, and a missing end token does so for LeVo~2 and YuE2. Their length limits differ. ACE-Step fixes a render duration in advance, so this statistic is not applicable. These diagnostics identify failures targeted by the gates; they do not substitute for music quality.

\subsection{Model-Preservation Probes and Uncertainty}

To distinguish model changes from sample changes, we teacher-force the codes of the same 500 reference songs, including the final $\eos$, under their complete requests. The conditional branch alone, without guidance and at temperature 1, provides distributions over $\Vm$. Reference NLL and predictive entropy are token-weighted over all songs. Their paired differences use per-song averages and therefore need not equal differences between the token-weighted means.

The same pass records the last-layer context distribution in (\ref{eq:context}). Its entropy is $H_t=-\sum_{j<t}p^t(j)\ln p^t(j)$. We average positions in consecutive 10-s blocks and weight a song's block means by their lengths. Context mass is partitioned into the first position, lyrics, the rest of the request, music older than 10\,s and the last 10\,s of music. These disjoint regions cover the strict past. For the lyric-region mass, a song's blocks receive equal weight; other region masses are position-weighted. Fixed reference inputs make the comparison independent of generated song lengths. The probes describe the last layer's context use and output distribution, rather than scoring song quality.

For the controlled benchmark and reference probes, reported intervals are paired 95\% bootstrap intervals over common requests. Each post-training variant is one training run and each request contributes one evaluated generation, so these intervals quantify variation across requests, not across training seeds; they are not corrected for multiple comparisons. We report paired intervals for the CLAP and reference-probe comparisons; evaluator-score comparisons and external rankings are descriptive.

\subsection{Implementation Details}
\label{sec:implementation}

Both post-trained variants start with a fresh optimizer and run on eight accelerators using BF16 and ZeRO-3. A rollout batch contains eight requests with eight songs each, reused for two optimization epochs. AdamW uses $\beta_1=0.9$, $\beta_2=0.98$, weight decay 0.1 and gradient-norm clipping at 1.0; the learning rate warms up over five updates to $2\times10^{-6}$ and then stays constant. The policy-ratio clip is 0.2. Our benchmark generations use language-model guidance $s=1.5$, temperature 0.9 without sampling truncation, a 16{,}384-token context, and the frozen decoder of Section~\ref{sec:decoder} (50 Euler steps, guidance 1.5). The $\lambda=0$ control stopped once at update 73 and was resumed from update 60 with the policy, optimizer moments and learning-rate schedule restored. Updates 61--72 of the first attempt were discarded; the retained trajectory has 120 updates, as does \method{}. Section~\ref{sec:dynamics} discusses the interruption.

\section{Results}
\label{sec:results}

\subsection{Music Quality Across Systems}
\label{sec:external}

Table~\ref{tab:external} reports the primary evaluator scores and secondary alignment and termination diagnostics. Both post-trained variants raise all three aggregate scores relative to SFT. \method{} reaches 4.474 on SongEval, 6.681 on SongBench and 7.642 on the Audiobox aggregate. It exceeds every external comparison system on SongBench and the Audiobox aggregate and trails only HeartMuLa on SongEval, indicating competitive full-song generation through the unified autoregressive interface. GRPO, in contrast, trails YuE2 on SongBench and four of the five external systems on the Audiobox aggregate.

\begin{table*}[t]
\centering
\caption{Music Evaluation on the 500 Test Requests (452 English, 48 Chinese)}
\label{tab:external}
\setlength{\tabcolsep}{8pt}
\begin{tabular}{@{}l c c c c c@{}}
\toprule
System & SongEval $\uparrow$ & SongBench $\uparrow$ & Audiobox aggregate & CLAP $\uparrow$ & Unfinished (\%) $\downarrow$ \\
 & (1--5) & (1--10) & (1--10) & & \\
\midrule
HeartMuLa~\cite{yang2026heartmula} & \textbf{4.559} & 6.333 & 7.603 & 0.247 & 1.4 \\
ACE-Step 1.5~\cite{gong2025acestep} & 4.028 & 6.169 & 7.529 & 0.321 & n/a \\
MiniMax-Music3~\cite{minimax2026music} & 3.933 & 5.804 & 7.372 & 0.273 & 0.2 \\
LeVo 2~\cite{lei2026levo2} & 3.987 & 6.059 & 7.553 & 0.245 & 0.6 \\
YuE2~\cite{yue2release} & 4.105 & 6.399 & 7.460 & \textbf{0.354} & 4.8 \\
\midrule
SFT & 3.908 & 5.992 & 7.331 & 0.351 & 3.6 \\
+ GRPO ($\lambda=0$) & 4.154 & 6.363 & 7.436 & 0.310 & \textbf{0.0} \\
+ \method{} (\sysname{}) & 4.474 & \textbf{6.681} & \textbf{7.642} & 0.322 & \textbf{0.0} \\
\bottomrule
\end{tabular}
\\[2pt]
{\footnotesize Scores are mean evaluator ratings; bold marks the largest reported score (or lowest unfinished share), not a significant advantage. Audiobox averages its four aesthetic axes, including production complexity. All primary scores use 500 songs; GRPO's CLAP uses 499. Unfinished outputs reach each system's native length limit; these limits differ, and ACE-Step fixes its duration before rendering. Our systems use guidance $s=1.5$.}
\end{table*}

Both variants sample an end token on every benchmark request, eliminating SFT's context-limit truncations. \method{} also scores above GRPO on all three evaluators and retains more text--audio alignment (CLAP 0.322 versus 0.310); the controlled analyses below isolate the anchor's contribution.

\subsection{What the Attention Anchor Changes}
\label{sec:posttrain}

The matched rows of Table~\ref{tab:external} test two parts of the design: whether the shared composite reward improves song generation, and what the attention anchor adds to it. Relative to SFT, \method{} gains 0.566 SongEval points, 0.689 SongBench points and 0.311 aggregate Audiobox points. GRPO also raises all three scores, but by less: 0.246, 0.371 and 0.105 points, respectively. These gains indicate the value of post-training under the shared reward, alongside the reduction of the failures targeted by its gates.

With the reward, requests and update count held fixed, \method{} exceeds GRPO by 0.320 SongEval, 0.318 SongBench and 0.206 Audiobox points, roughly half to two-thirds of its gain over SFT. In this single-run comparison, the anchor therefore accounts for a substantial part of the gains. \method{} also adheres more closely to the musical description: relative to GRPO, it gains 0.012 [0.008, 0.017] in CLAP and thus retains approximately 30\% of the alignment otherwise lost during unanchored optimization.

\textbf{Failure removal and model change.} Table~\ref{tab:posttrain} connects failure removal with model-preservation diagnostics. Degeneration falls from 29 of 500 SFT songs to one with GRPO and none with \method{}. Both post-trained models sample an end token on every request; the one remaining GRPO failure is a 10.0-s identical-code run. This near-identical improvement suggests that failure removal stems mainly from the shared post-training recipe. The anchor's distinct effect also appears on fixed reference inputs: relative to GRPO, its reference NLL is lower by 0.0026 [0.0022, 0.0029]\,nats and its predictive entropy by 0.0124 [0.0111, 0.0136]\,nats. These correspond to 12\% and 15\% less per-song change from SFT, respectively. Their absolute magnitudes are small and their role is to characterize preservation, not to substitute for song evaluation. The generated durations also decrease under both recipes; the duration factor discourages very early endings without fixing the duration distribution.

\begin{table}[t]
\centering
\caption{Failure and Model-Preservation Diagnostics}
\label{tab:posttrain}
\setlength{\tabcolsep}{5pt}
\begin{tabular}{@{}l c c c@{}}
\toprule
Measure & SFT & GRPO & \method{} \\
\midrule
No sampled $\eos$ (songs) & 18 & 0 & 0 \\
Identical-code run $\geq$10\,s (songs) & 28 & 1 & 0 \\
Degenerate, either (songs) & 29 & 1 & 0 \\
Mean duration (s) & 198.8 & 161.6 & 164.1 \\
\midrule
Reference NLL (nats) & 3.2849 & 3.3051 & 3.3026 \\
Predictive entropy (nats) & 3.2590 & 3.3433 & 3.3312 \\
\bottomrule
\end{tabular}
\\[2pt]
{\footnotesize Failure counts use all 500 generations. Reference NLL and predictive entropy use the same 500 teacher-forced reference songs and are token-weighted. They measure policy change on fixed inputs, not generated-song quality.}
\end{table}

\subsection{Where Does the Attention Go?}
\label{sec:attention-analysis}

\begin{figure*}[t]
\centering
\includegraphics[width=\textwidth]{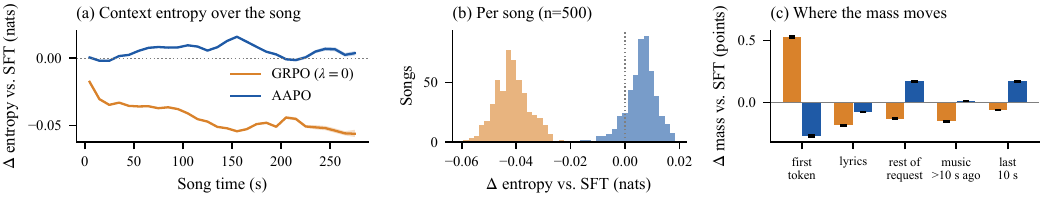}
\caption{Last-layer context usage on the same 500 teacher-forced reference songs. (a)~Paired context-entropy change from SFT per 10-s block (mean and 95\% interval; blocks reached by at least 100 songs). (b)~Per-song entropy change. (c)~Change in whole-context mass on the first position, lyrics, rest of the request, music older than 10\,s and the last 10\,s (mean and 95\% interval). GRPO and \method{} share all post-training settings except the anchor.}
\label{fig:attention}
\end{figure*}

Fig.~\ref{fig:attention} examines the context distribution that the anchor directly regularizes. On identical reference inputs, GRPO's context entropy is below SFT's on all 500 songs, by 0.0415\,nats on average [0.0409, 0.0420]. \method{} remains close to SFT, with a mean change of $+0.0058$ [0.0053, 0.0063]\,nats. The difference is more pronounced late in a song: GRPO's entropy reduction averages 0.0275\,nats in a song's first 30\,s and 0.0472 in its last 30\,s. The anchor preserves the breadth of the context distribution even though each update is anchored only to its own rollout policy, never directly to SFT.

The region masses explain this narrowing. GRPO adds 0.533 percentage points to the first position, an attention sink~\cite{xiao2024efficient}, and reduces the whole-context mass of every other region. \method{} moves 0.273 points away from the sink, mainly toward the rest of the request and recent music. Half the sum of absolute changes in the five region masses is 0.35 points for \method{} against 0.53 for GRPO. This is preservation of overall breadth, not of every region: both policies slightly reduce the lyrics' share of the remaining context. Together with the development-model distillation probe in Table~\ref{tab:context-insights}, this distinguishes preserving context allocation from simply increasing entropy. Attention weights alone do not establish causal information use; here they accompany higher evaluator scores, smaller output-distribution drift and greater CLAP alignment.

\subsection{Training Dynamics and Numerical Stability}
\label{sec:dynamics}

\begin{figure*}[t]
\centering
\includegraphics[width=\textwidth]{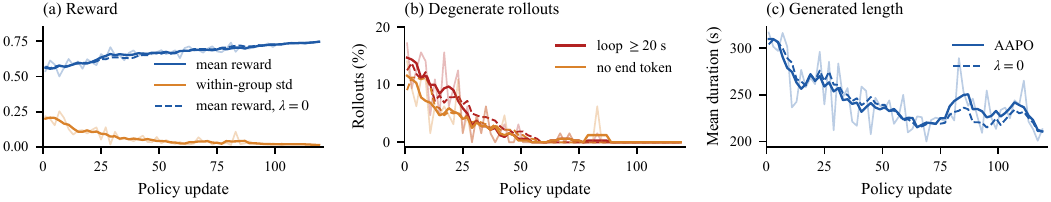}
\caption{Training dynamics of the controlled runs (64 rollouts per batch; thin: raw, thick: 5-batch moving average; dashed: GRPO, $\lambda=0$). (a)~Mean gated reward and within-group standard deviation. (b)~Shares with an identical-code run of at least 20\,s or no sampled end token. (c)~Mean generated duration. The training loop threshold is 20\,s, while benchmark diagnostics use 10\,s.}
\label{fig:dynamics}
\end{figure*}

Fig.~\ref{fig:dynamics} follows the 3{,}840 retained rollouts of each controlled run. Between the first and last ten batches, mean reward rises from 0.578 to 0.737 for \method{} and from 0.580 to 0.738 for GRPO. The within-group reward standard deviation falls from 0.157 to 0.018 and from 0.155 to 0.020, respectively; no group has zero variance. The last degenerate training rollout occurs at update 83 with the anchor and 53 without it. Thus the anchor brings neither a higher training reward nor faster removal of gated failures. Its effects emerge in the held-out evaluator, alignment, policy and attention measurements.

The logged anchor divergence is exactly zero on first-epoch updates, when current and sampling policies coincide, and at most $9.7\times10^{-6}$ afterward. This indicates small attention displacement per update alongside the cumulative preservation effects; the divergence alone does not determine the relative gradient magnitude. At update 73, the first attempt of the GRPO control stopped when its rollout validator rejected an output ID outside $\Vm$. Because the rollout engine masks such IDs to zero probability, the rejection points to a fault in the numerical sampling path. Resuming from update 60 completed the remaining updates without another stop; \method{} completed uninterrupted. This single event in the control run is insufficient to establish a causal stability benefit. Teacher-forced reference passes produce no non-finite hidden values in either model and do not exercise the sampling step where the fault arose.

\section{Discussion}
\label{sec:discussion}

\textbf{Realizing quality at a fixed representation rate.} \sysname{} retains 25\,Hz, so post-training must improve thousands of interdependent decisions at this temporal resolution. With the tokenizer, decoder and generator architecture fixed, full-song optimization improves evaluated quality and substantially reduces rollout failures.

\textbf{Supervision granularity and musical realization.} OPSD offers fine-grained self-distillation, but its failure in our music experiment motivates examining how reference information becomes useful code-level guidance. Code perturbations motivate the hypothesis that token identity can be too specific to a realization. Attention provides a candidate relational constraint: regulate context use while allowing code predictions to change. Within the shared reward-based recipe, \method{} scores higher than GRPO on all three evaluators and retains more text alignment, context breadth and reference likelihood, supporting this constraint without establishing that representational ambiguity caused the distillation failure.

\textbf{What the measurements establish.} The system results establish feasibility, not the optimality of 25\,Hz or a causal advantage from text initialization: matched rate and initialization ablations are absent. Text--audio alignment also does not fully test compositional instruction following. Fixed-input probes measure changes in attention allocation and output distributions, not a causal account of musical quality. Likewise, CLAP similarity after perturbation does not establish perceptual equivalence. The primary evaluators cover different attributes, including Audiobox's descriptive production-complexity axis; their disagreement argues against treating any one judge as a complete quality measure~\cite{gao2023scaling}.

\textbf{Scope and next steps.} Each post-training variant is one run; request-level intervals do not measure training-seed variation. Repeated runs and a tuned token-level KL baseline would further test the anchor's quality and preservation benefits. Training assumes reference durations and adds attention computation quadratic in song length. Evaluation covers English and Chinese text-to-song requests within a 16K context. Broader languages, compositional instructions and human listening studies remain useful tests.

\textbf{Broader impact.} Generated songs can resemble existing recordings or identifiable performers. We release inference code and weights for research use, but not the training data. Outputs should be identified as machine-generated, and imitation of identifiable singers requires their consent.

\section{Conclusion}
\label{sec:conclusion}

\sysname{} retains a 25-Hz mixed-music stream and places instruction processing and code prediction in one pretrained backbone. Our OPSD experiment shows that dense supervision proven in reasoning need not transfer directly to reliable music continuation. Perturbation probes reveal low code agreement despite high audio-embedding similarity, suggesting that the particular code realization need not be the object of constraint. We instead investigate relations over context positions. \methodlong{} uses attention to regulate context allocation while decoded-song rewards guide the outcome. With the representation and architecture fixed, post-training improves SongEval, SongBench and Audiobox scores and nearly eliminates degeneration; attention anchoring further raises all three scores and retains more text alignment and measured model behavior than unanchored GRPO. This offers a route to improving long-form generation while better preserving the unified model's conditioning behavior.

\bibliographystyle{IEEEtran}
\bibliography{refs}

\end{document}